\documentclass{article}

\usepackage[T1]{fontenc}
\usepackage{amsmath}
\usepackage{algorithm}
\usepackage{algpseudocode}
\usepackage[percent]{overpic}
\usepackage{textcomp}
\usepackage{xcolor}
\definecolor{figgreen}{HTML}{C2E2B3}
\usepackage{soul}
\definecolor{figyellow}{HTML}{FFF8E5}
\definecolor{figpink}{HTML}{F7CAAF}
\definecolor{figgrey}{HTML}{D7E2DC}
\definecolor{figblue}{HTML}{D8E9F5}
\definecolor{blue2}{HTML}{DEECF0}
\definecolor{red2}{HTML}{C2E2B3}
\usepackage{multirow}
\usepackage{makecell}

\usepackage{pifont}

\usepackage{tikz}
\usetikzlibrary{arrows.meta, positioning, shapes.geometric, decorations.pathreplacing, fit, backgrounds, calc}

\usepackage{microtype}
\usepackage{graphicx}
\usepackage{subfigure}
\usepackage{booktabs} % for professional tables

\usepackage{hyperref}

\makeatletter
\expandafter\def\csname ver@algorithmic.sty\endcsname{2025/01/01}
\expandafter\def\csname opt@algorithmic.sty\endcsname{}
\makeatother

\usepackage[accepted]{mlsys2025}

\makeatletter
\renewcommand{\Notice@String}{Preprint.\@}
\makeatother

\mlsystitlerunning{xInfer: Elastic Parallelism and Load Balancing for Offline LLM Inference}

\begin{document}

\twocolumn[
\mlsystitle{xInfer: Elastic Parallelism and Load Balancing for Long-Tail Offline LLM Inference}

% unless you've provided the [accepted] option to the mlsys2025


\mlsyssetsymbol{equal}{*}

\begin{mlsysauthorlist}
\mlsysauthor{Ao Sun*}{to}
\mlsysauthor{Yinghao Chen*}{to}
\mlsysauthor{Shiju Wang}{to}
\mlsysauthor{Weilin Zhao}{to}
\mlsysauthor{Yuxiang Huang}{to}
\mlsysauthor{Chaojun Xiao\dag}{to}
\mlsysauthor{Xu Han\dag}{to}
\mlsysauthor{Zhiyuan Liu}{to}
\end{mlsysauthorlist}

\mlsysaffiliation{to}{Tsinghua University}

\mlsyscorrespondingauthor{Chaojun Xiao}{xcj@tsinghua.edu.cn}
\mlsyscorrespondingauthor{Xu Han}{han-xu@tsinghua.edu.cn}

\mlsyskeywords{Machine Learning, MLSys}

\vskip 0.3in

\begin{abstract}
% 不用斜体
Offline LLM inference issues a fixed batch of requests at once and
optimizes whole batch's completion time rather than the latency of any
single request. 
It is the foundation of various LLM applications, e.g., data curation, model evaluation, 
reinforcement-learning rollout, etc.
These workloads often exhibit
highly skewed, long-tail output lengths, which expose two weaknesses in
inference engines whose TP/DP layout is fixed at launch:
(I) low arithmetic
intensity: the growing KV-Cache shrinks the runnable batch and pushes
arithmetic intensity below the hardware ridge point, leaving decode
memory-bound. (II)
load imbalance: a few long requests keep running after their peers
finish, and because generation lengths are unpredictable, no static schedule
can avoid it.
We
present \textbf{xInfer}, an inference system that adapts both its parallel layout
and its request placement at runtime. To raise arithmetic intensity, Flexible
Parallelism Switching consolidates data-parallel replicas into larger
tensor-parallel groups at the price of extra intra-node all-reduce
communication. Whether this trade pays off depends on the evolving workload,
so a performance model profiled and fitted ahead of time, achieving
five-fold cross-validated $R^2\!\geq\!0.96$, lets the runtime coordinator predict candidate-layout
makespans and switch only when the expected gain outweighs the reconfiguration
cost. Dedicated re-sharding optimizations further shrink this cost by
$2.6\times$. Layout adaptation alone cannot fix load imbalance across
instances, so a two-level Distributed Overflow Queue redistributes
requests within and across nodes off the critical decode path. To our knowledge, xInfer is the first
inference system to drive runtime parallelism switching with a performance
model grounded in arithmetic intensity. Across three long-tail offline workloads
with Qwen3-8B/14B/32B on up to 32 H100 GPUs, xInfer achieves end-to-end speedups of up to $1.46\times$ over
vLLM and $1.49\times$ over SGLang.

\end{abstract}
]



\printAffiliationsAndNotice{\textsuperscript{*}Equal contribution, \textsuperscript{\textdagger}Corresponding author.}

\section{Introduction}

While Large Language Models (LLMs)~\citep{team2025kimi, guo2025deepseek, comanici2025gemini} are best known for powering interactive, latency-sensitive applications such as chatbots, a large and growing share of their compute is spent offline~\cite{guo2025deepseek,yang2025qwen3,team2025kimik2}. In offline inference, a fixed set of requests is issued at once and processed as a batch, and the optimization objective is the batch \textit{makespan} rather than per-request latency~\cite{blendserve2024,seesaw2025}. For a fixed batch, minimizing makespan is equivalent to maximizing aggregate token throughput.
Such workload is observed in various scenarios in LLM research and applications. For instance, 
data curation and model evaluation~\cite{blendserve2024}, synthetic-data generation~\cite{guo2025deepseek,yang2025qwen3}, and RL rollouts~\cite{guo2025deepseek,team2025kimik2} all fall into this regime.

Among offline workloads, a particularly challenging and increasingly common type exhibits highly skewed, long-tail output lengths: most requests finish quickly while a few run very long. Rollout generation for RL with verifiable rewards (RLVR)~\cite{guo2025deepseek,team2025kimik2} is a prime example, with trajectory lengths varying by orders of magnitude across tasks and exhibiting pronounced long tails within batches~\cite{zhou2025rlwild,wang2025rollpacker}. Figures~\ref{fig:ailif} and~\ref{fig:lengthdist} show that this pattern recurs across all three workloads we measure and drives increasing load imbalance toward the generation tail.

\begin{figure*}
  \begin{center}
    \includegraphics[width=0.85\textwidth]{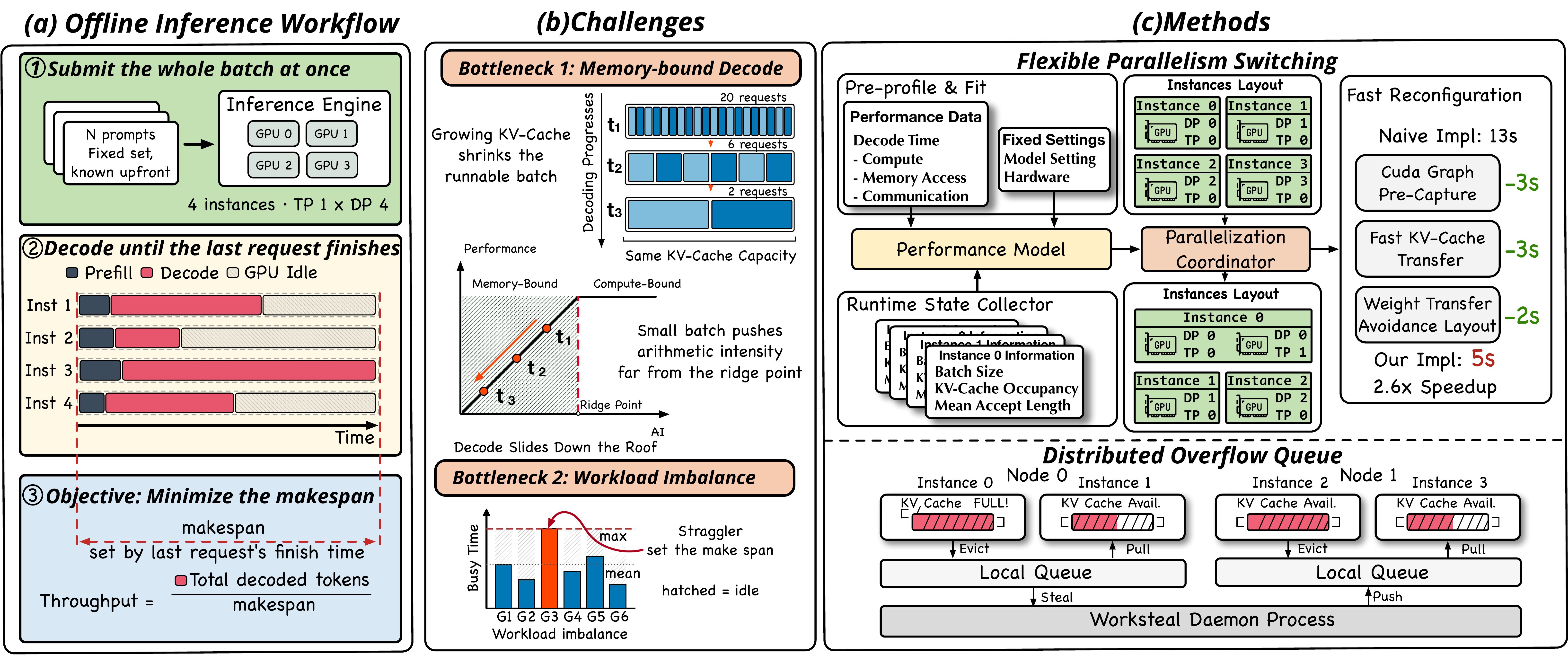}
  \end{center}
  \caption{Overview of xInfer. (a) The offline inference workflow: the whole batch is submitted at once to an engine whose TP/DP layout is fixed at launch, and the objective is to minimize the batch makespan. (b) The two bottlenecks. Memory-bound decode: growing contexts widen each request's KV footprint within a fixed KV-Cache capacity, shrinking the runnable batch and sliding decode down the roofline. Workload imbalance: the slowest straggler sets the makespan while the rest idle. (c) xInfer's two methods: Flexible Parallelism Switching, where an ahead-of-time-fitted performance model lets a runtime coordinator predict candidate makespans and pick the TP/DP layout, and fast-reconfiguration optimizations cut switching cost from 13\,s to 5\,s, and the two-level Distributed Overflow Queue, where instances evict overflow requests into a node-local queue and underutilized nodes steal work from saturated peers.}\label{fig:overview}
\end{figure*}

As Figure~\ref{fig:overview}(b) shows, long-tail offline workloads expose two bottlenecks that engines with a fixed TP/DP layout handle poorly. Both concentrate in the decode phase, which fills at least $97.4\%$ of engine busy time in our traces (\S~\ref{sec:characterize}). \noindent\textbf{Low arithmetic intensity.} As decoding progresses, the growing KV-Cache increases per-request memory traffic and shrinks the runnable batch, holding arithmetic intensity below the hardware ridge point for nearly the entire batch (Figure~\ref{fig:ailif}). \noindent\textbf{Load imbalance.} A few long requests keep running after their peers finish, leaving faster instances idle, and the imbalance worsens steadily toward the decode tail (Figure~\ref{fig:ailif}). Because autoregressive generation runs until it probabilistically samples an end-of-sequence token, output length cannot be known in advance~\cite{fastserve2026}, so no static schedule can consistently balance this load.

Recent offline-inference systems offer only partial solutions to address the aforementioned bottlenecks. One line estimates or ranks output lengths as a prior to length-aware scheduling~\cite{fu2024ltr,qiu2024ssjf,zheng2026tie}, but long-tail generation lengths remain difficult to predict reliably~\cite{fastserve2026,zhou2025rlwild}. Another line overlaps operations~\cite{nanoflow2025} or batches requests with reordering for resource overlap and prefix sharing~\cite{blendserve2024,batchllm2026}, without increasing decode arithmetic intensity. Both lines, however, leave the TP/DP layout unchanged during generation. Because the layout pins per-GPU KV-Cache capacity, the runnable decode batch, and with it arithmetic intensity, remains capped no matter how requests are ordered or overlapped. These approaches therefore schedule around the decode bottleneck rather than removing it.

We present \textbf{xInfer}, the first inference system to combine \textbf{parallel switching} at runtime under a \textbf{throughput-oriented} objective with a \textbf{model-driven decision}, backed by an arithmetic-intensity-grounded latency model, and \textbf{long-tail rebalancing} across instances. As illustrated in Figure~\ref{fig:overview}(c), xInfer adapts both its parallel layout and its request placement at runtime through two complementary techniques.

\ul{\textit{Flexible Parallelism Switching}} (\S~\ref{sec:switching}) targets low arithmetic intensity. Our key insight is that neither pure data parallelism nor any fixed TP degree is uniformly best. TP shards model weights and consolidates requests into larger batches, freeing per-GPU HBM for KV-Cache and raising decode arithmetic intensity, but adds a per-layer all-reduce. Data parallelism therefore wins on short contexts, where communication outweighs this benefit, while tensor parallelism wins once the growing KV-Cache starves per-instance batches. An offline batch moves from the first regime toward the second as decoding proceeds. The best layout depends jointly on live batch size and KV-Cache occupancy, model size, and hardware, making any single-threshold policy insufficient. xInfer therefore consolidates data-parallel replicas into larger tensor-parallel groups at runtime. An ahead-of-time-fitted performance model predicts per-layout decode latency, and a runtime coordinator uses it to estimate multi-step makespan and select the layout. Acting on these decisions pays off only if the switch itself is cheap: executing one requires reconfiguring weights, KV-Cache state, communicators, and CUDA graphs, and this cost eats directly into the predicted gain. xInfer cuts it by up to $2.6\times$ with a bit-reversal weight layout, pipelined KV-Cache transfer, and CUDA graphs shared across TP layouts.

The \ul{\textit{Distributed Overflow Queue}} (\S~\ref{sec:overflowqueue}) targets load imbalance with a two-level work-stealing design that keeps queue and network coordination off the critical decode path. Background CPU daemons rebalance work while GPUs continue decoding. A shared per-node queue absorbs imbalance among co-located instances, while underutilized nodes steal surplus sequences from saturated peers within a per-node KV-Cache budget, exchanging only the token ids of migrated sequences. Redistributed requests are re-prefilled at the receiver, trading a little recomputation for avoiding costly cross-node KV-Cache transfer.

This paper makes four contributions. We (i) characterize long-tail offline LLM inference and build a performance model predicting decode latency across TP/DP layouts with five-fold cross-validated $R^2\geq0.96$; (ii) design Flexible Parallelism Switching, which adapts the layout at runtime while cutting reconfiguration cost by $2.6\times$; (iii) design the Distributed Overflow Queue to rebalance requests within and across nodes off the critical decode path; and (iv) implement xInfer in over 17K lines of Python, C++, and CUDA, achieving end-to-end speedups of up to $1.46\times$ over vLLM and $1.49\times$ over SGLang across Qwen3-8B/14B/32B.

\section{Background and Motivation}\label{sec:background}
\subsection{Offline, Throughput-Oriented LLM Inference}

As shown in Figure~\ref{fig:overview}(a), offline inference receives all requests up front and optimizes batch makespan rather than per-request latency. Without per-request SLOs, this objective permits request reordering, migration, and execution-layout changes---freedoms xInfer exploits to address long-tail workloads, with RLVR rollout as a representative example.

\subsection{Tensor Parallelism in LLM Inference}

Tensor Parallelism (TP)~\cite{shoeybi2019megatron, narayanan2021efficient} partitions a model's weights across multiple GPUs. Each pair of consecutive linear layers, such as the QKV and output projections in attention or the up and down projections in the FFN, is sharded jointly: the first weight matrix is split column-wise and the second row-wise, so every GPU computes a partial result locally and a single all-reduce per pair aggregates the partial sums into the full output.

A higher TP degree shards weights across more GPUs, freeing per-GPU HBM for KV-Cache, enabling greater batch concurrency, and raising the arithmetic intensity of the linear projections (\S~\ref{sec:tp_impact}). Its tradeoff is a per-layer all-reduce that adds latency, so existing practice uses TP only when a model cannot fit on a single GPU and restricts it to high-bandwidth intra-node links (e.g., NVLink).

Crucially, in existing inference systems such as vLLM~\cite{vllm2023} and SGLang~\cite{sglang2024}, the TP degree is chosen at launch and held constant for the engine's lifetime---the assumption that xInfer removes fundamentally.

\subsection{Characterizing Long-Tail Offline Decode}
\label{sec:characterize}

\begin{figure}[t]
\centering
\includegraphics[width=0.92\columnwidth]{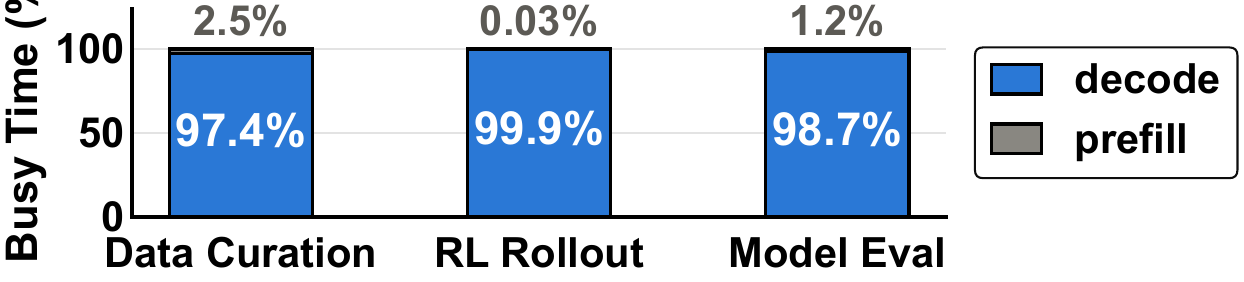}
\caption{Decode and prefill shares of engine busy time in the three evaluated traces. Decode accounts for at least $97.4\%$ of busy time.}
\label{fig:decodeshare}
\end{figure}

\begin{figure}[t]
\centering
\includegraphics[width=\columnwidth]{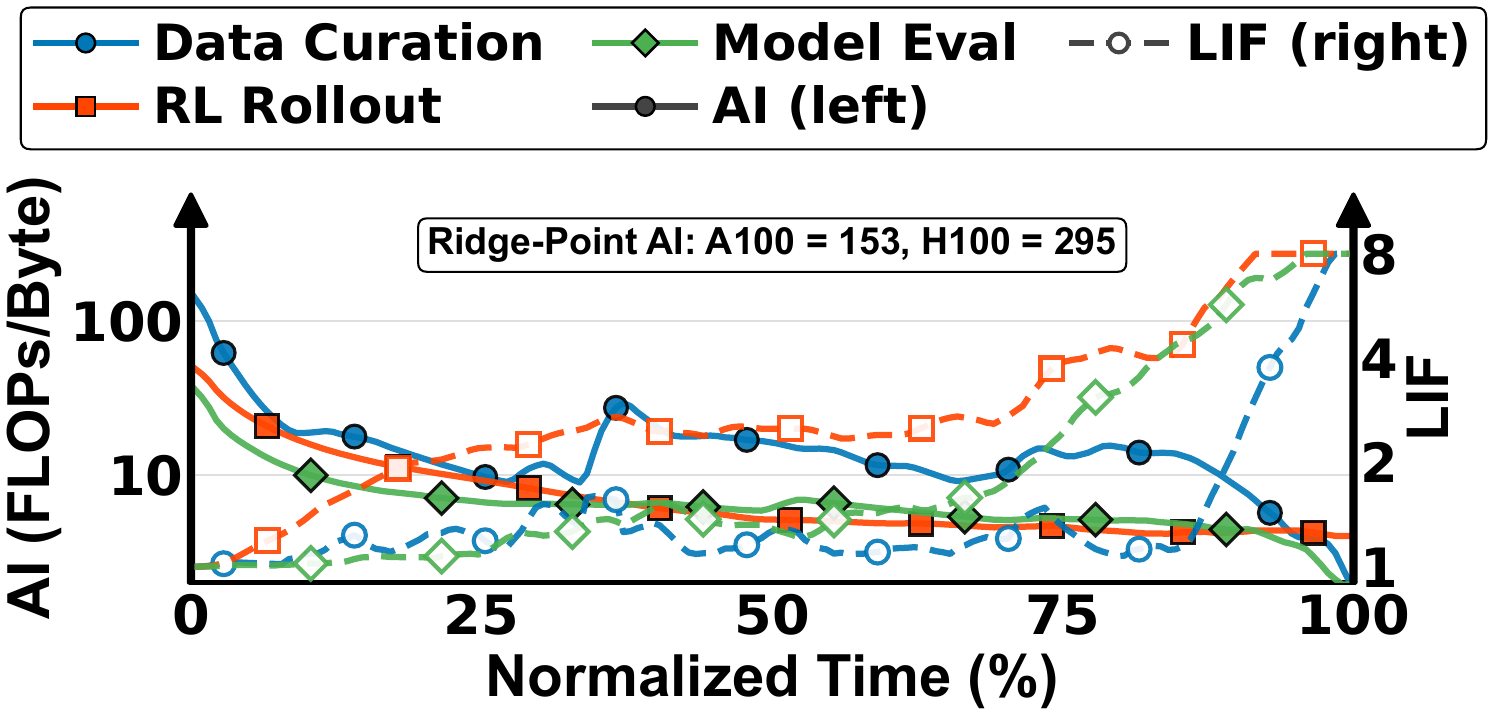}
\caption{Arithmetic intensity (AI, solid, log scale) and load imbalance factor (LIF, dashed, max/mean instance load) over Qwen3-8B generation on eight TP\,=\,1 instances on one 8$\times$H800 node. A100 and H100 ridge points are annotated directly. AI generally declines while LIF rises toward the tail.}
\label{fig:ailif}
\end{figure}

\textit{\textbf{Decode dominates the offline-inference timeline, and it is memory-bound.}} Figure~\ref{fig:decodeshare} shows that decode occupies $97.4$--$99.9\%$ of engine busy time across the three evaluated traces. More critically, decode is fundamentally memory-bound. In each decode step, the model outputs only one token per request, yet must load the entire model weights from HBM and read all previously stored KV-Cache entries to compute attention.
This results in substantial memory traffic for very little arithmetic work, yielding an extremely low arithmetic intensity.

The problem worsens as the LLM autoregressively generates tokens, since the KV-Cache grows with every step. Figure~\ref{fig:ailif} shows that decode arithmetic intensity generally declines and stays below the annotated A100 ridge point (AI\,=\,153) for nearly all of a batch's lifetime, although data curation briefly starts above it. It remains well below the H100 ridge point (AI\,=\,295). Furthermore, as contexts lengthen, each request occupies more KV-Cache slots, capping the maximum batch concurrency. Growing context lengths thus compound: they raise per-request memory I/O and reduce batch concurrency at once, driving arithmetic intensity progressively lower and leaving GPU compute severely underutilized.

\begin{figure}[t]
\centering
\includegraphics[width=\columnwidth]{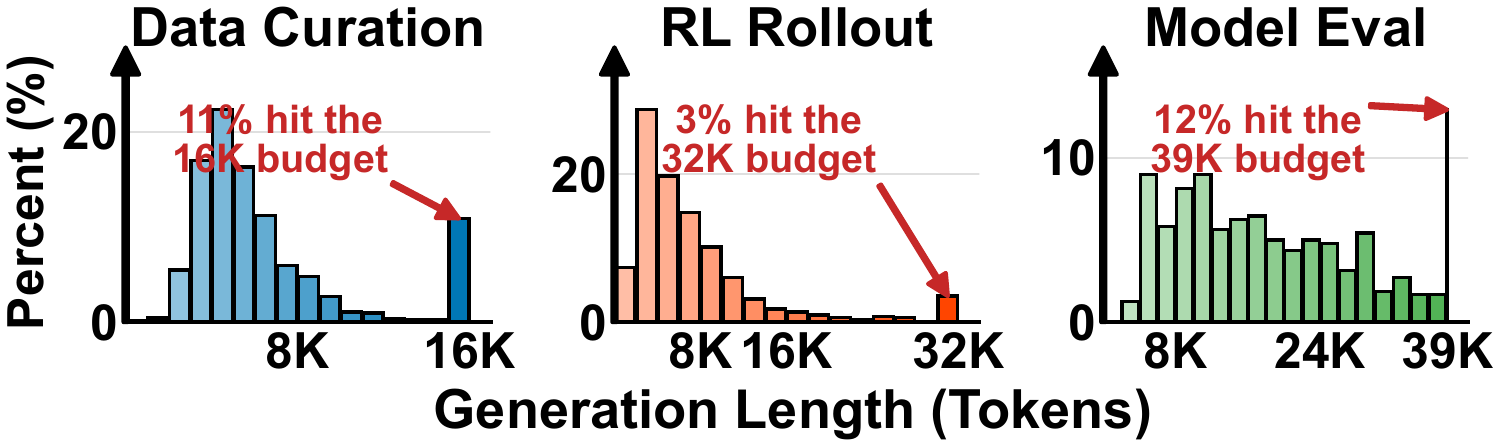}
\caption{Generation-length distributions measured from saved Qwen3-8B responses. Across all three workloads, most responses finish relatively early while a small fraction extends to much longer lengths, revealing pronounced long tails.}
\label{fig:lengthdist}
\end{figure}

\textit{\textbf{Long-tailed output lengths cause severe workload imbalance across data-parallel instances.}} 
Figure~\ref{fig:lengthdist} shows strongly skewed generation lengths across all three workloads: most requests finish at relatively short lengths, while a sparse tail runs substantially longer and dominates the remaining work. Figure~\ref{fig:ailif} shows the resulting system-level effect: LIF rises as short requests finish and long requests increasingly dominate the surviving batch. Such behavior is widely observed across diverse models and datasets in RLVR and other offline generation workloads~\cite{wang2025rollpacker, qin2025seer, liu2025rhymerl}.
This distribution leads to severe workload imbalance across inference instances, as a small fraction of long-running requests forces faster-finishing instances to idle. Moreover, output lengths are inherently difficult to predict~\cite{fastserve2026,fu2024ltr}, since each request decodes until it samples an end-of-sequence token and its length is revealed only at completion. This renders static load balancing strategies largely infeasible.

\subsection{An Arithmetic-Intensity Analysis of Decode}
We analyze the arithmetic intensity (AI) of the two core operator classes in the decode phase, fused attention and linear projections, to quantify why the decode phase is severely memory-bound. Table~\ref{tab:notation} summarizes the notation.

\begin{table}[t]
\centering
\caption{Notation used in the decode phase analysis.}
\label{tab:notation}
\renewcommand{\arraystretch}{1.2}
\small
\begin{tabular}{cl}
\hline
\textbf{Symbol} & \textbf{Description} \\
\hline
$B$     & Batch size (number of concurrent requests) \\
$S$     & Per-request context length (accumulated tokens) \\
$H$     & Model hidden size \\
$N$     & Number of attention heads \\
$D$     & Head dimension ($D = H / N$) \\
$b$     & Element size in bytes (e.g., $b{=}2$ for FP16) \\
$G$     & Total number of GPUs \\
$t$     & Tensor parallelism degree \\
\hline
\end{tabular}
\end{table}

\textbf{Fused attention.}
During decoding, each attention head processes a single query against the full KV-Cache via a fused kernel (e.g., FlashAttention~\cite{dao2022flashattention}, FlashInfer~\cite{ye2025flashinfer}), performing $4DS$ FLOPs while accessing $(2SD + 2D)\cdot b$ bytes from HBM. The arithmetic intensity is:
\begin{equation}
\mathrm{AI_{attn}} = \frac{4DS}{(2SD + 2D) \cdot b} = \frac{2S}{(S+1) \cdot b} \approx \frac{2}{b}
\label{eq:ai_attn}
\end{equation}
where the approximation holds for $S \gg 1$. This is \textit{independent of both batch size $B$ and context length $S$}. For FP16, $\mathrm{AI_{attn}} \approx 1$ FLOP/byte, far below the FP16 ridge point of modern GPUs (${\approx}153$ on A100, ${\approx}295$ on H100). Although the per-head AI is constant, $B$ and $N$ jointly determine the number of parallel heads ($BN$) launched as concurrent thread blocks. In practice, $BN$ must exceed the GPU's SM count to achieve high SM utilization.

\begin{table}[t]
\centering
\caption{Arithmetic intensity of a decode GEMM with unsharded dimensions $k{=}n{=}4096$ in FP16. TP shards $n$ while consolidating batches. Ridge point at FP16 Tensor Core peak: A100 ${\sim}153$, H100 ${\sim}295$ FLOP/byte.}
\label{tab:tp_ai}
\renewcommand{\arraystretch}{1.2}
\small
\begin{tabular}{ccccc}
\hline
\textbf{TP} & \textbf{$m$ (batch)} & \textbf{$k$} & \textbf{$n$} & \textbf{AI (FLOP/byte)} \\
\hline
1 & 64  & 4096 & 4096 & 62.1  \\
2 & 128 & 4096 & 2048 & 117.0 \\
4 & 256 & 4096 & 1024 & 195.0 \\
\hline
\end{tabular}
\end{table}

\textbf{Linear projections.}
The linear layers (QKV, output, gate, up, down projections) are standard GEMMs. For a projection of shape $(B, H_{in}) \times (H_{in}, H_{out})$, since $B \ll H_{in}, H_{out}$ during decoding, the weight matrix dominates memory access:
\begin{equation}
  \mathrm{AI_{linear}} = \frac{2BH_{in}H_{out}}{(BH_{in} + H_{in}H_{out} + BH_{out}) \cdot b} \approx \frac{2B}{b}
\label{eq:ai_linear}
\end{equation}
Unlike attention, this scales linearly with $B$, but even at $B{=}64$ with FP16, $\mathrm{AI_{linear}} \approx 64$ FLOP/byte, still below the A100 ridge point.

\textbf{Impact of Tensor Parallelism.}
\label{sec:tp_impact}
Switching from pure data parallelism ($\mathrm{TP}{=}1$) to $\mathrm{TP}{=}t$ consolidates requests from $t$ DP replicas onto one TP group, increasing the per-GPU batch from $B$ to $B t$ while splitting weights by $t$. The weight-dominated approximation in Eq.~\ref{eq:ai_linear} suggests an upper-bound improvement of $t\times$. Accounting for activation traffic, Table~\ref{tab:tp_ai} gives $1.88\times$ and $3.14\times$ for TP\,=\,2 and TP\,=\,4.

\begin{table}[t]
\centering
\caption{Aggregate steady-state decode throughput (K~tokens/s) of Qwen3-8B on one 8-GPU H800 node under uniform prefix lengths. The best layout per context length (bold) shifts non-monotonically, and no fixed TP/DP layout is uniformly best.}
\label{tab:tpsweep}
\renewcommand{\arraystretch}{1.15}
\small
\setlength{\tabcolsep}{5pt}
\begin{tabular}{@{}lcccc@{}}
\toprule
\multirow{2}{*}{\textbf{Context}} & \multicolumn{4}{c}{\textbf{Layout (TP $\times$ DP, 8 GPUs)}} \\
\cmidrule(l){2-5}
& \textbf{1$\times$8} & \textbf{2$\times$4} & \textbf{4$\times$2} & \textbf{8$\times$1} \\
\midrule
\textbf{4K}  & \textbf{21.6} & 21.1 & 21.2 & 17.2 \\
\textbf{8K}  & 11.8 & 13.3 & \textbf{13.7} & 11.6 \\
\textbf{12K} & 8.5 & \textbf{9.5} & 8.6 & 7.9 \\
\textbf{16K} & 5.5 & 6.7 & \textbf{7.0} & 6.3 \\
\bottomrule
\end{tabular}
\end{table}

However, TP does \textit{not} improve attention: under TP$=t$, the per-GPU batch increases to $B t$ but heads per GPU decrease to $N/t$, keeping total parallel heads per GPU at $B N$, identical to the DP-only case. The per-head AI remains $2/b$ (Eq.~\ref{eq:ai_attn}), and since $B N$ is unchanged, SM utilization is also unaffected.

The analysis yields two design requirements. First, higher TP can improve linear-projection efficiency and KV-Cache capacity, but its all-reduce overhead and limited benefit for attention make no TP degree uniformly optimal. Because batch size and context length evolve during decoding, xInfer must select the parallel layout at runtime. Second, changing TP does not eliminate stragglers across independent groups, so xInfer must also redistribute requests from saturated groups to idle ones. These requirements motivate Flexible Parallelism Switching and the Distributed Overflow Queue, respectively.

\section{xInfer: System Design}
Figure~\ref{fig:overview}(c) shows how xInfer realizes these two requirements. \textit{Flexible Parallelism Switching} (\S~\ref{sec:switching}) uses a calibrated performance model to select the TP/DP layout as batch size and context length evolve. The \textit{Distributed Overflow Queue} (\S~\ref{sec:overflowqueue}) moves requests from saturated to underutilized instances through a node-local queue and cross-node work stealing.

\subsection{Flexible Parallelism Switching}
\label{sec:switching}

Table~\ref{tab:tpsweep} shows why xInfer selects layouts at runtime. For Qwen3-8B on an 8-GPU H800 node, pure data parallelism is fastest at 4K context because TP communication outweighs its arithmetic-intensity benefit. At longer contexts, consolidation through TP improves performance by up to $1.27\times$. The best TP degree changes non-monotonically with context length (TP\,=\,$1 \to 4 \to 2 \to 4$) and also depends on batch size, model, and hardware. A threshold on any single signal is therefore insufficient.

\subsubsection{Performance Model}
\label{sec:perf_model}

xInfer predicts per-step decode latency for each candidate layout using the operator decomposition from \S~\ref{sec:background}:
\begin{equation}
T_{\text{step}} = T_{\text{attn}} + T_{\text{linear}} + T_{\text{comm}}\,,
\label{eq:perf_total}
\end{equation}
where the terms capture fused attention, linear projections, and TP communication. Fixed execution overhead is absorbed by the fitted intercepts. The model uses two runtime observables: batch size $B$ and total KV-Cache tokens $N_{\text{token}}=\sum_{i=1}^{B}s_i$, where $s_i$ is the context length of sequence $i$.

\textbf{Attention latency.}
Fused attention is dominated by reading the KV-Cache from HBM, so its latency scales with $N_{\text{token}}$:
\begin{equation}
T_{\text{attn}} = \alpha_{\text{attn}} \cdot N_{\text{token}} + \beta_{\text{attn}}\,,
\label{eq:perf_attn}
\end{equation}
where the fitted coefficients absorb model and hardware characteristics.

\begin{figure}[t]
\centering
\includegraphics[width=\columnwidth]{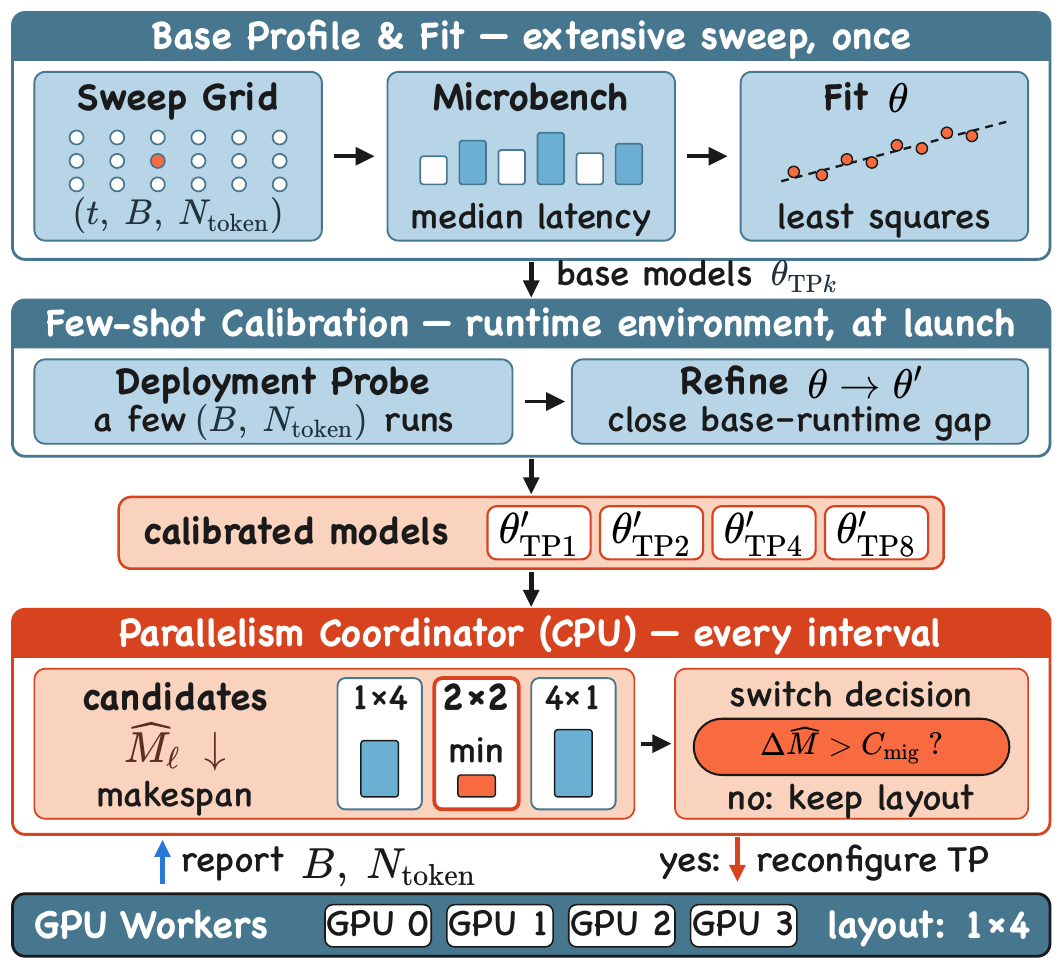}
\caption{Performance-model pipeline. Extensive profiling fits a base performance model for each TP degree, and few-shot calibration adapts it to the runtime environment before inference. At runtime, the coordinator predicts each candidate layout's makespan and switches only when the expected saving exceeds the migration cost.}
\label{fig:profiling_flow}
\end{figure}

\textbf{Linear projection latency.}
Linear projections transition from a memory-bound regime, whose weight-loading cost is nearly constant in $B$, to a compute-bound regime that scales with $B$. We model this transition with a differentiable LogSumExp approximation to the Roofline maximum~\cite{williams2009roofline,boyd2004convex}. Its smooth transition avoids the hard maximum's non-differentiable kink during nonlinear least-squares fitting:
\begin{equation}
T_{\text{linear}} = \mathrm{smax}\!\left(\beta_{\text{w}},\, \alpha_{\text{comp}} \cdot B + \beta_{\text{comp}},\, \lambda\right),
\label{eq:perf_linear}
\end{equation}
where $\beta_{\text{w}}$ is the memory-bound floor and $\alpha_{\text{comp}}B+\beta_{\text{comp}}$ is the compute-bound cost:
\begin{equation}
\mathrm{smax}(x, y, \lambda) = \frac{1}{\lambda}\ln\!\left(e^{\lambda x} + e^{\lambda y}\right),
\label{eq:smooth_max}
\end{equation}
where $\lambda$ controls transition sharpness. In implementation, we use the numerically stable equivalent $\max(x,y)+\lambda^{-1}\ln(1+e^{-\lambda|x-y|})$. Equating the memory-bound floor $\beta_{\text{w}}$ with the compute-bound cost $\alpha_{\text{comp}}B+\beta_{\text{comp}}$ gives the crossover:
\begin{equation}
B^{*} = \frac{\beta_{\text{w}} - \beta_{\text{comp}}}{\alpha_{\text{comp}}}\,.
\label{eq:crossover}
\end{equation}
Below $B^{*}$, consolidation through TP can improve utilization. Above $B^{*}$, further TP provides little compute benefit.

\textbf{Communication and system overhead.}
TP adds an all-reduce whose payload scales with $B$:
\begin{equation}
T_{\text{comm}} = \alpha_{\text{comm}} \cdot B + \beta_{\text{base}}\,.
\label{eq:perf_comm}
\end{equation}
Because all-reduce cost is set by the interconnect rather than by GPU compute or memory, folding it into $T_{\text{linear}}$ or $T_{\text{attn}}$ would blur their fits. xInfer therefore fits $T_{\text{comm}}$ as a separate term, and omits it for $\mathrm{TP}{=}1$.

\begin{figure}[t]
\centering
\includegraphics[width=\columnwidth]{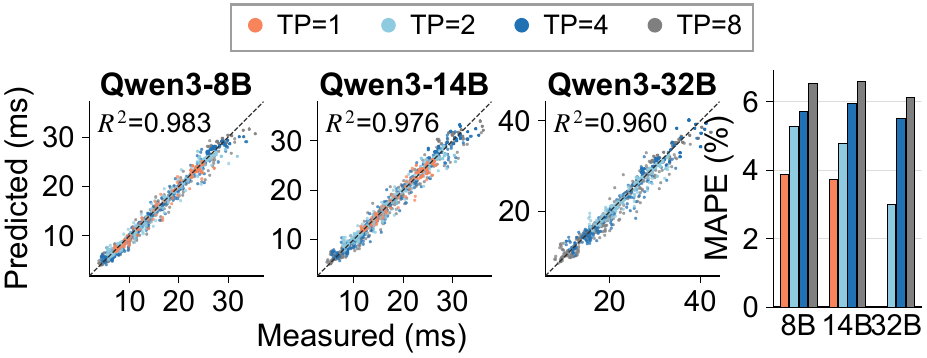}
\caption{Five-fold cross-validated performance-model accuracy on H100 GPUs. Parity plots achieve $R^2$ values of 0.983, 0.976, and 0.960 for Qwen3-8B, 14B, and 32B. Per-TP MAPE remains below $7\%$.}
\label{fig:linear_fit}
\end{figure}

\textbf{Ahead-of-time profiling and performance-model fitting.}
Vidur~\cite{agrawal2024vidur} predicts inference performance by profiling and composing operator runtimes. In our production engine, however, operator-level instrumentation perturbs CUDA Graph replay and misses graph-level effects, so we fit each decode step end to end. The performance model must be accurate in the runtime environment it serves, yet an exhaustive latency sweep is too expensive to repeat for every deployment, so fitting proceeds in two stages, as shown in Figure~\ref{fig:profiling_flow}. First, we profile decode latency over a grid of $(B,N_{\text{token}})$ points and fit the coefficients of Eqs.~\ref{eq:perf_attn}--\ref{eq:perf_comm} with Levenberg--Marquardt least squares~\cite{gavin2019levenberg}, yielding one base performance model per TP degree. At launch, a few measurements in the runtime environment refine these parameters, so one base model transfers to new hardware without repeating the sweep. Figure~\ref{fig:linear_fit} evaluates generalization through five-fold cross-validation over batch-size columns, excluding every KV length at each held-out batch size from fitting. It achieves pooled $R^2=0.960$--$0.983$ and per-TP MAPE below $7\%$ on H100 GPUs.

\subsubsection{Parallelism Coordinator}
\label{sec:coordinator}

At runtime, a parallelism coordinator runs as a CPU process outside the GPU execution path. Through shared memory, it collects worker state, predicts candidate-layout makespans, and issues reconfiguration commands.

\begin{figure}[t!]
\centering
\includegraphics[width=0.8\columnwidth]{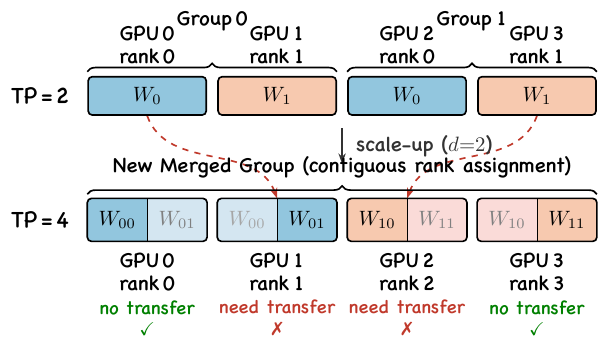}
\caption{Conventional contiguous rank layout during scale-up from TP\,=\,2 to TP\,=\,4 on 4~GPUs. GPU\,1 (rank\,1) needs $W_{01}$ but holds $W_1$, and GPU\,2 (rank\,2) needs $W_{10}$ but holds $W_0$, so inter-GPU weight transfers (red arrows) are required.}
\label{fig:naive}
\end{figure}

At each decision epoch, workers report $B$, $N_{\text{token}}$, and their active TP degree. The coordinator obtains a consistent snapshot with a three-phase protocol: it waits for every worker's ready flag, reads all reported fields, and then clears the flags. It enumerates layouts $\mathcal{L}=\{\ell\mid\sum_{g\in\ell}t_g=G\}$, where $\ell$ partitions $G$ GPUs into groups with valid TP degrees $t_g$. Because groups execute independently, the slowest group determines the layout's makespan. A one-step prediction is myopic as contexts grow, so the coordinator estimates each layout's $N$-step makespan:
\begin{equation}
\widehat{M}_{\ell}^{(N)} = \max_{g \in \ell}\, \sum_{i=0}^{N-1} \hat{T}_g\bigl(B_g^{(i)},\, N_{\text{token},g}^{(i)},\, \theta_{t_g}\bigr)\,,
\label{eq:lookahead}
\end{equation}
where $\hat{T}_g$ is the model for TP degree $t_g$. At each simulated step, the coordinator increments $N_{\text{token},g}$ by the projected batch size. While the result exceeds the layout's KV-Cache capacity, it first computes the current mean context length $\bar{S}_g=N_{\text{token},g}/B_g$, then updates $N_{\text{token},g}\gets N_{\text{token},g}-\bar{S}_g$ and $B_g\gets B_g-1$. It then chooses
$\ell^{*}=\arg\min_{\ell}\widehat{M}_{\ell}^{(N)}+C_{\text{mig}}(\ell_{\text{cur}},\ell)$, where $C_{\text{mig}}$ estimates the weight and KV-Cache redistribution cost (\S~\ref{sec:reconfig}). Including the current layout with zero migration cost ensures that xInfer switches only when the predicted gain exceeds the estimated transition cost.

\subsubsection{Fast Reconfiguration}
\label{sec:reconfig}
Dynamically changing TP degree requires reconfiguring weights, KV-Cache state, communication groups, and CUDA graphs. xInfer reduces the dominant data-path costs with three optimizations; the measured transition time includes communication-group updates.

\paragraph{Transfer-Free Weight Layout for TP Scale-Up.}

\begin{figure}[t!]
\centering
\includegraphics[width=0.8\columnwidth]{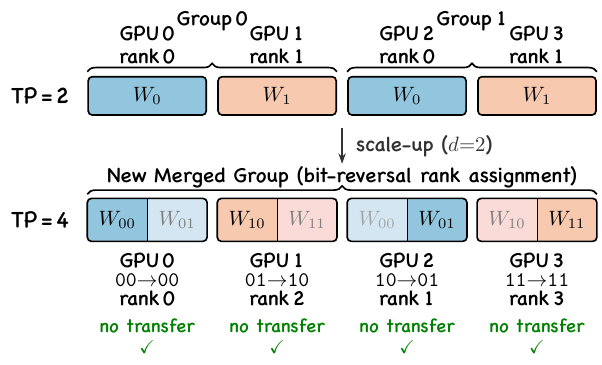}
\caption{Bit-reversal rank layout during scale-up from TP\,=\,2 to TP\,=\,4 on 4~GPUs. The bit-reversal permutation assigns the merged TP\,=\,4 group as [GPU\,0, GPU\,2, GPU\,1, GPU\,3], placing GPUs with the same shard on consecutive ranks. Each GPU's required sub-shard (highlighted) is already a contiguous sub-region of its existing shard, so re-sharding is purely local.}
\label{fig:bitrev}
\end{figure}

Figure~\ref{fig:naive} shows that a conventional contiguous rank layout assigns some GPUs weight shards they do not hold during TP scale-up. Consider two TP\,=\,2 groups: [GPU~0 ($W_0$), GPU~1 ($W_1$)] and [GPU~2 ($W_0$), GPU~3 ($W_1$)]. Merging them in GPU order forces GPU~1 to fetch $W_{01}$ from GPU~0. Figure~\ref{fig:bitrev} shows xInfer's alternative. It orders the merged group by bit reversal---[GPU~0, GPU~2, GPU~1, GPU~3]---so GPUs holding the same shard occupy adjacent ranks. Each target shard is then a contiguous slice of local weights.

More generally, let $\mathrm{br}_m(i)$ be the $m$-bit reversal of $i$. For initial TP degree $t=2^p$, global rank $r$ receives TP rank $\mathrm{br}_p(r\bmod t)$. When scaling by $d=2^q$, a process at position $i+tj$ in the merged group originally holds shard $\mathrm{br}_p(i)$. The identity
\[
  \mathrm{br}_{p+q}(i + tj) = \mathrm{br}_p(i) \cdot d + \mathrm{br}_q(j)
\]
shows that its new shard is the $\mathrm{br}_q(j)$-th $1/d$ slice of its local shard. Scale-up therefore requires only local slicing. Scale-down must still aggregate remote shards.

\paragraph{Fast KV-Cache Transfer.}
After TP groups merge, the new group must retain all active sequences. Re-prefilling them is expensive, so xInfer transfers their KV-Cache over NVLink. Entries for locally retained attention heads remain in place. The rest move to their new owners.

\begin{figure}[t]
\centering
\includegraphics[width=\columnwidth]{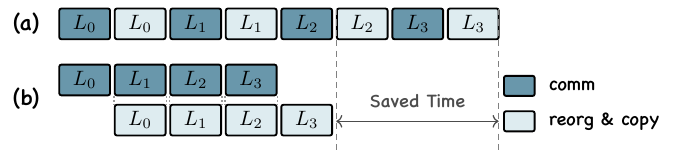}
    \caption{Pipelined KV-cache transfer. (a) Without pipelining, communication and reorganization proceed sequentially for each layer group. (b) With pipelining, the communication of the next layer group overlaps with the reorganization of the current one, reducing total transfer time.}
    \label{fig:kv_pipeline}
\end{figure}

Transfer volumes are uneven because source groups hold different numbers of sequences. xInfer uses DeepEP's irregular all-to-all primitive~\cite{deepep2025}: it partitions each token's KV-Cache by attention head into $d$ slices, where $d$ is the TP scale-up factor, and dispatches each slice independently.

Limited free GPU memory prevents transferring all layers at once. xInfer therefore transfers small groups of consecutive layers and pipelines their processing. As Figure~\ref{fig:kv_pipeline} shows, DeepEP communicates one group while xInfer reorganizes the previously received group into the destination KV-Cache.

\paragraph{Shared CUDA Graphs Across TP Layouts.}
Re-capturing CUDA graphs at each switch is prohibitively slow, so xInfer captures every valid TP configuration during initialization and keeps all captures resident. What makes this affordable is that the candidate configurations share one set of static tensors and one graph memory pool rather than each holding its own. The shared buffers are sized for the worst case: the largest TP degree determines the maximum batch size, while the smallest TP degree determines the maximum hidden dimension. Each graph addresses the required slices of these buffers, so switching layouts simply activates an already-captured graph without re-capturing.

Graph replay also requires stable parameter addresses despite re-sharding. xInfer allocates unified backing storage for model parameters and the KV-Cache, then exposes configuration-specific slices at fixed addresses. This storage also lets KV-Cache capacity expand or contract with TP degree. The coordinator uses the resulting per-layout capacity when evaluating candidates.

Together, these optimizations reduce a TP\,=\,$4\to8$ transition for Qwen3-14B with a full KV-Cache from approximately 13\,s to 5\,s. Figure~\ref{fig:overview} reports the resulting $2.6\times$ speedup.

\subsection{Distributed Overflow Queue}
  \label{sec:overflowqueue}
  Data-parallel instances manage separate KV-Caches and scheduling queues. Long-tailed generation lengths can therefore exhaust one instance while leaving another idle. Locally re-queuing evicted requests cannot correct this imbalance.

  \begin{algorithm}[tbp]
  \small
  \caption{Per-instance scheduling with the two-level distributed overflow queue. Blue marks the intra-node shared queue. Green marks cross-node work stealing.}
  \label{alg:overflow-schedule}
  \begin{algorithmic}[1]
  \Require Waiting queue $\mathcal{W}$, running queue $\mathcal{R}$, node-local shared queue $\mathcal{Q}_L$, free-page reserve threshold $\tau_{\text{free}}$
  \While{instance is running}
      \State \colorbox{blue2}{\strut\Call{TryAdopt}{$\mathcal{Q}_L, \mathcal{W}$}} \Comment{adopt local or stolen work}
      \State \colorbox{red2}{\strut\Call{PublishBudget}{$\mathcal{R}$}} \Comment{advertise spare capacity}
      \If{\Call{CanDoStep}{}}
          \While{\Call{ShouldPrefill}{}}
              \State $B \gets$ \Call{SchedPrefill}{$\mathcal{W}, \mathcal{R}$}
              \State \Call{Forward}{$B$, \textsc{Prefill}}
          \EndWhile
          \While{\Call{CanDecode}{}}
              \State $B \gets \emptyset$
              \ForAll{$r \in \mathcal{R}$ in FIFO order}
                  \While{$\neg$\Call{CanAllocKV}{$r$}}
                      \State $v \gets \mathcal{R}.\text{popLast}()$ and \Call{DeallocKV}{$v$}
                      \State \colorbox{blue2}{\strut$\mathcal{Q}_L.\text{putNowait}(v)$} \label{line:preempt-call}
                  \EndWhile
                  \State \Call{AllocKV}{$r$} and $B \gets B \cup \{r\}$
              \EndFor
              \State \Call{Forward}{$B$, \textsc{Decode}}
          \EndWhile
      \EndIf
  \EndWhile
  \Statex
  \Procedure{TryAdopt}{$\mathcal{Q}, \mathcal{W}$}
      \While{$\mathit{FreePages} / \mathit{TotalPages} \geq \tau_{\text{free}}$}
          \State $r \gets \mathcal{Q}.\text{tryPop}()$
          \If{$r = \texttt{nil}$} \textbf{break} \EndIf
          \State $\mathcal{W}.\text{add}(r)$
      \EndWhile
  \EndProcedure
  \Statex
  \Procedure{PublishBudget}{$\mathcal{R}$} \Comment{free KV tokens}
      \If{$\mathit{FreePages}/\mathit{TotalPages} < \tau_{\text{free}}$}
          \State $c \gets 0$ \Comment{below reserve, accept nothing}
      \Else
          \State $c \gets \max\bigl(0, F - |\mathcal{R}|\,h\bigr)$
      \EndIf
      \State publish $c$ as the node's steal token budget
  \EndProcedure
  \Statex
  \Procedure{DaemonLoop}{}  \Comment{Background process, one per node}
      \If{received \textsc{Steal}$(c_p)$ from peer $p$}
          \State \colorbox{red2}{\strut pack requests by cost $\ell_r+h$ within $c_p$ and reply \textsc{Work}}
      \ElsIf{received \textsc{Work}$(S)$ from a peer}
          \State \colorbox{red2}{\strut push $S$ into $\mathcal{Q}_L$}
      \ElsIf{$\mathcal{Q}_L$ empty \textbf{and} budget $c > 0$}
          \State \colorbox{red2}{\strut split $c$ evenly and send \textsc{Steal}$(c_p)$ to every peer $p$}
      \EndIf
  \EndProcedure
  \end{algorithmic}
  \end{algorithm}

  Algorithm~\ref{alg:overflow-schedule} presents xInfer's two-level distributed overflow queue. Within a node, co-located instances share queue $\mathcal{Q}_L$. An instance that cannot extend a request evicts it to $\mathcal{Q}_L$ with non-blocking \texttt{put\_nowait}. Instances whose fraction of free KV-Cache pages exceeds a reserve threshold $\tau_{\text{free}}$ ($10\%$ in our implementation) adopt queued requests. The reserve keeps an adopter from taking work it would immediately re-evict. This path balances load without network communication.

  Across nodes, background daemons perform decentralized, pull-based work stealing. An underutilized node first reserves $h$ future KV tokens for each running request, then advertises its remaining capacity as $c=\max(0,F-|\mathcal{R}|h)$. It divides this budget evenly across peers and sends each a steal request. A peer knows the exact context length $\ell_r$ of each queued request and returns only requests whose context plus $h$ future tokens fit the assigned budget. The receiver re-prefills these requests and still enforces the page reserve and $B_{\max}$.

  Migration sends only token ids. The receiver re-prefills each sequence instead of transferring its KV-Cache over the inter-node network. ZMQ communication remains inside the daemons, while GPU workers interact only with non-blocking \texttt{mp.Queue} endpoints. These decentralized, kilobyte-scale messages avoid KV transfer's model-dimension scaling and stay off the GPU critical path.

  \begin{figure}[t]
  \centering
  \includegraphics[width=\columnwidth]{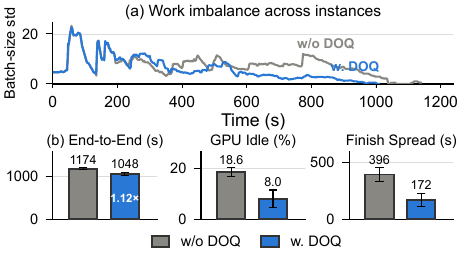}
  \caption{Distributed Overflow Queue (DOQ) microbenchmark with eight Qwen3-8B TP\,=\,1 instances on one 8$\times$H800 node. Each instance emulates an independent node peer without inter-node network transfer. (a)~Cross-instance batch imbalance over time. (b)~Makespan, GPU idle fraction, and finish spread across three runs.}
  \label{fig:doq_balance}
  \end{figure}

  Figure~\ref{fig:doq_balance} isolates the stealing policy by treating eight single-GPU Qwen3-8B instances on one node as emulated node peers. It does not measure inter-node communication. We use DeepScaleR with a 32K generation limit and a per-instance batch size of 96, which creates enough KV-Cache pressure to trigger request evictions. Panel~(a) shows that stealing keeps instances draining together during the long tail, while the cross-instance batch-size spread persists without stealing. Across three runs in Panel~(b), stealing improves makespan by $1.12\times\pm0.04$, reduces GPU idle time from $18.6\%$ to $8.0\%$, and narrows the finish spread from 396\,s to 172\,s. When no KV-Cache saturates, stealing is inactive and the two configurations coincide.

\section{Evaluation}
\label{sec:eval}

\subsection{Experimental Setup}
\label{sec:eval_setup}

\textit{\textbf{Hardware.}} We evaluate one 8$\times$H100-SXM5-80GB node with NVLink and four such nodes (32 GPUs), each with eight 400\,Gb/s NDR InfiniBand NICs.
\begin{figure*}[t]
\centering
\includegraphics[width=0.85\textwidth]{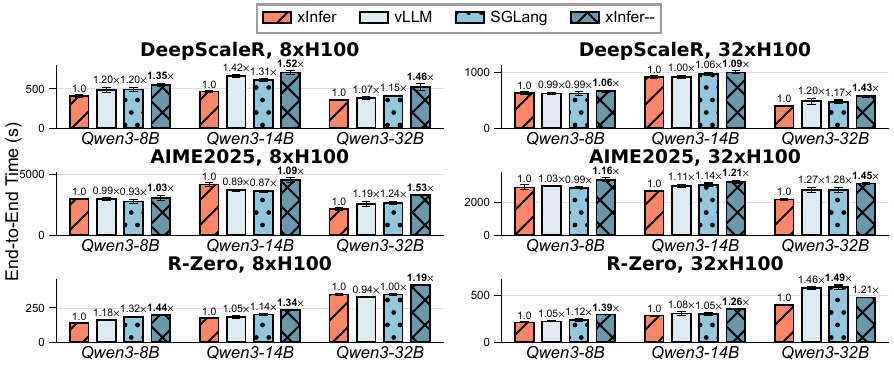}
\caption{End-to-end generation time on DeepScaleR (top), AIME2025 (middle), and R-Zero (bottom) for 8$\times$H100 (left) and 32$\times$H100 (right). R-Zero times are normalized to vLLM's mean generated-token count. Lower is better. Error bars show standard deviation over completed repeats. Annotations show each method's time relative to xInfer (``1.0'').}
\label{fig:main_results}
\end{figure*}

\textit{\textbf{Baselines.}} We compare against two widely used open-source engines: \textbf{SGLang}~\cite{sglang2024}, known for continuous batching and RadixAttention, and \textbf{vLLM}~\cite{vllm2023}, known for PagedAttention. We also include \textbf{xInfer\--\--}, our system with a fixed TP/DP layout and without FPS or DOQ, but with the same PagedAttention, prefix caching, and overlap scheduling.

All baselines with fixed TP/DP layouts use the default minimum TP degree that fits each model: TP\,=\,1 for Qwen3-8B/14B and TP\,=\,2 for Qwen3-32B. The best fixed TP degree depends on the batch size and evolving output lengths, so tuning it on each trace would grant oracle workload knowledge unavailable before generation. xInfer starts from the same layouts and builds its performance model using only the known model and hardware, before seeing the workload. At runtime, it adapts from live batch and KV-Cache state without trace-specific profiling.

\textit{\textbf{Models.}} We evaluate dense Qwen3-8B, 14B, and 32B models~\cite{yang2025qwen3}, with per-GPU batch sizes of 128, 96, and 48, respectively.

\textit{\textbf{Workloads.}} We evaluate three workloads that represent the long-tail offline-inference scenarios characterized in \S~\ref{sec:characterize}: DeepScaleR~\cite{luo2025deepscaler} for RL rollout with a 16K generation limit, AIME2025 for model evaluation with a 39K limit, and R-Zero for data curation with an 8K limit. These workloads span different output scales and tail shapes. Each submits a fixed batch of prompts, and execution ends only after all responses complete.

\textit{\textbf{Metric.}} We report end-to-end batch-completion time from the first request's start to the last request's completion. For a fixed batch, lower completion time is equivalent to higher throughput.

\textit{\textbf{Protocol.}} We repeat each configuration up to five times, reshuffle prompts, and report the mean and standard deviation over completed repeats. DeepScaleR and AIME2025 use temperature $0$, yielding nearly identical output lengths across methods. R-Zero's nonzero temperature changes output lengths, so we normalize each method's elapsed time to vLLM's mean total tokens for the corresponding model and deployment scale. This equal-work comparison avoids treating shorter sampled generations as higher system throughput. xInfer times include all layout decisions and reconfiguration overhead.

\subsection{Main Results}
\label{sec:eval_main}

\begin{figure*}[t]
\centering
\includegraphics[width=\textwidth]{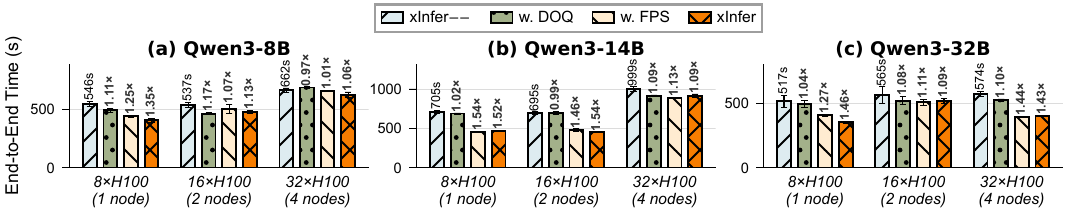}
\caption{Ablation on DeepScaleR 16K for Qwen3-8B, 14B, and 32B. Bars in each group show xInfer\--\--, DOQ only, FPS only, and the full system from left to right. Error bars show standard deviation over repeats. Annotations above bars show speedup relative to xInfer\--\--.
}
\label{fig:ablation}
\end{figure*}

Figure~\ref{fig:main_results} reports all 18 model, workload, and deployment configurations. xInfer improves over xInfer\--\-- in every case by $1.03$--$1.53\times$, with its largest gains over the two state-of-the-art baselines appearing for Qwen3-32B and at larger scale. Results for 8B and 14B are more workload-dependent because their higher concurrency leaves less room for TP consolidation.

\textbf{Single-node (8$\times$H100).}
On DeepScaleR, xInfer is fastest for all three models, improving over vLLM by $1.07$--$1.42\times$, SGLang by $1.15$--$1.31\times$, and xInfer\--\-- by $1.35$--$1.52\times$. The other workloads show a stronger model-size effect. On AIME2025, xInfer trails the faster baseline at 8B and 14B, but the 32B configuration reaches $1.19\times$/$1.24\times$/$1.53\times$ over vLLM/SGLang/xInfer\--\--. On R-Zero, it leads both baselines at 8B and 14B, stays within $6\%$ at 32B, and gains $1.19$--$1.44\times$ over xInfer\--\--.

\textbf{Multi-node (32$\times$H100).}
At four nodes, xInfer improves over xInfer\--\-- by $1.06$--$1.45\times$. The 32B results show the clearest gains over the two baselines: $1.20\times$/$1.17\times$ over vLLM/SGLang on DeepScaleR, $1.27\times$/$1.28\times$ on AIME2025, and $1.46\times$/$1.49\times$ on R-Zero. These runs include real ZMQ, InfiniBand, and re-prefill overhead and match Figure~\ref{fig:doq_balance}, where DOQ reduces cross-instance imbalance.

For 8B and 14B, xInfer is generally close to the faster baseline: within $1\%$ on DeepScaleR-8B/14B, $1.11$--$1.14\times$ on AIME2025-14B, and $1.05$--$1.08\times$ on R-Zero-14B. These variations indicate that a long output tail creates optimization opportunity but does not alone determine the benefit; model memory footprint, tail shape, and deployment scale jointly control the gains from FPS and DOQ.

\subsection{Ablation Study}
\label{sec:eval_ablation}

Starting from xInfer\--\--, we enable DOQ, FPS, or both. Figure~\ref{fig:ablation} reports DeepScaleR 16K results for all three models at one, two, and four nodes. FPS contributes most when model size favors layout adaptation, whereas DOQ benefits greater cross-instance imbalance.

FPS is the main contributor for the larger models. For Qwen3-14B, FPS alone provides $1.46$--$1.54\times$ on one and two nodes, where DOQ alone has little effect. For Qwen3-32B, FPS reaches $1.44\times$ at four nodes, compared with $1.10\times$ from DOQ. DOQ has its clearest standalone effect for Qwen3-8B at two nodes, where it delivers $1.17\times$. Its contribution for Qwen3-32B also increases from $1.04\times$ on one node to $1.10\times$ on four nodes, matching the greater opportunity for cross-node rebalancing at scale.

Combining FPS and DOQ improves every setting by $1.06$--$1.54\times$ over xInfer\--\--, including cases where either mechanism alone is ineffective. On four-node Qwen3-8B, DOQ and FPS alone provide $0.97\times$ and $1.01\times$, but their combination reaches $1.06\times$. The complementarity is stronger on one-node Qwen3-8B, where the full system reaches $1.35\times$, versus $1.25\times$ with FPS and $1.11\times$ with DOQ alone. TP/DP changes the imbalance exposed to DOQ, so gains are not additive: on four-node Qwen3-14B, FPS alone reaches $1.13\times$ versus $1.09\times$ for the full system.

\section{Related Work}
% 可能需要和 Table 1 原有内容对一下
\textbf{Throughput-oriented offline inference.}
Prior systems improve throughput in three ways. First, operation-level schedulers overlap compute, memory, and communication or reorder requests to exploit shared prefixes and complementary resource use~\cite{nanoflow2025,blendserve2024,batchllm2026}. Second, elastic engines reconfigure tensor, pipeline, or expert parallelism as workload state changes~\cite{seesaw2025,amoeba2025,flyingserve2026,moebius2026}. Their policies typically follow stage boundaries or thresholds on individual signals. xInfer instead predicts makespan across TP/DP layouts with a profiled performance model and multi-step lookahead, switching only when the expected gain amortizes reconfiguration. Third, cross-instance schedulers migrate requests or their KV-Cache to relieve imbalance~\cite{llumnix2024,yuan2025cascadeinfer}. xInfer targets the offline decode tail and re-prefills stolen requests, avoiding large KV-Cache transfers while minimizing batch makespan.

\textbf{Optimizing long-tail generation.}
Prior work reduces long-tail generation cost through early termination, dynamic compute allocation, request scheduling, and faster token generation. Certaindex~\cite{fu2026certaindex} detects answer stabilization to terminate converged test-time reasoning and allocate token budgets dynamically. RLVR systems use generation histories to guide scheduling and speculative decoding~\cite{liu2025rhymerl,qin2025seer}, adapt speculation to the memory-bound decode tail~\cite{hu2026taming,chen2025respec}, or increase concurrency through oversampling~\cite{team2025kimi}. RollPacker combines tail batching with TP adjustments between rollout steps using a preemption-count heuristic~\cite{wang2025rollpacker}. xInfer instead performs model-driven TP/DP adaptation within a fixed-batch inference run and rebalances work across inference instances.

\section{Conclusion}
% In this paper, we present xInfer, an efficient inference system that accelerates the generation phase of RLVR training via two complementary techniques: Flexible Parallelism Switching and a Distributed Overflow Queue. Comprehensive evaluations demonstrates thet xInfer achieves up to 2.36$\times$ speedup over vLLM and 1.36$\times$ over SGLang.
We presented xInfer, an elastic system for throughput-oriented offline LLM inference under skewed long-tail workloads, built on two complementary techniques: Flexible Parallelism Switching, which dynamically reconfigures TP/DP to maximize arithmetic intensity, and a Distributed Overflow Queue, which rebalances requests within and across nodes. Across three long-tail workloads using Qwen3-8B/14B/32B on up to 32 H100 GPUs, xInfer achieves end-to-end speedups of up to $1.46\times$ over vLLM and $1.49\times$ over SGLang. These results show that long-tail offline inference requires adapting both execution layout and request placement rather than optimizing either bottleneck alone. We note that xInfer's underlying engine is still relatively naive: its single-layout performance does not yet match the heavily optimized vLLM and SGLang, and our CUDA Graph handling in particular leaves room for finer-grained optimization. Since the end-to-end gains stem from Flexible Parallelism Switching and the Distributed Overflow Queue rather than kernel-level tuning, a more polished engine would only widen the margin. Our current evaluation targets dense models. Extending to MoE and other sparse architectures remains future work.

\bibliography{example_paper}
\bibliographystyle{mlsys2025}

%%%%%%%%%%%%%%%%%%%%%%%%%%%%%%%%%%%%%%%%%%%%%%%%%%%%%%%%%%%%%%%%%%%%%%%%%%%%%%%
%%%%%%%%%%%%%%%%%%%%%%%%%%%%%%%%%%%%%%%%%%%%%%%%%%%%%%%%%%%%%%%%%%%%%%%%%%%%%%%
% SUPPLEMENTAL CONTENT AS APPENDIX AFTER REFERENCES
%%%%%%%%%%%%%%%%%%%%%%%%%%%%%%%%%%%%%%%%%%%%%%%%%%%%%%%%%%%%%%%%%%%%%%%%%%%%%%%
%%%%%%%%%%%%%%%%%%%%%%%%%%%%%%%%%%%%%%%%%%%%%%%%%%%%%%%%%%%%%%%%%%%%%%%%%%%%%%%
% \appendix
% \section{Please add supplemental material as appendix here}
% %
% Put anything that you might normally include after the references as an appendix here, {\it not in a separate supplementary file}. Upload your final camera-ready as a single pdf, including all appendices.

%%%%%%%%%%%%%%%%%%%%%%%%%%%%%%%%%%%%%%%%%%%%%%%%%%%%%%%%%%%%%%%%%%%%%%%%%%%%%%%
%%%%%%%%%%%%%%%%%%%%%%%%%%%%%%%%%%%%%%%%%%%%%%%%%%%%%%%%%%%%%%%%%%%%%%%%%%%%%%%

\end{document}